\documentclass[11pt, hyphens]{kimreview}
\usepackage{tikz}
\usepackage{bm}
\usepackage{amsmath}
\usepackage{amssymb}
\usepackage{epstopdf} 
\usepackage{wrapfig}  
\usepackage{lipsum}   
\usepackage{url}
\usepackage{xpatch}
\usepackage{dcolumn}
\newcolumntype{d}[1]{D{.}{.}{#1}} 

\usepackage[style=numeric-comp,sorting=none,backend=biber, maxbibnames=50,giveninits=true]{biblatex}

\usepackage{hyperref}
\usepackage{xurl}
\hypersetup{breaklinks=true}
\renewbibmacro{in:}{}
\DeclareBibliographyAlias{article}{custom}
\DeclareFieldFormat{pages}{#1}
\DeclareFieldFormat{url}{\url{#1}}
\DeclareBibliographyDriver{article}{%
  \usebibmacro{bibindex}%
  \usebibmacro{begentry}%
  \usebibmacro{author/editor+others/translator+others}%
  \setunit{\labelnamepunct}\newblock
  \usebibmacro{title}%
  \newunit\newblock
  \usebibmacro{byauthor}%
  \newunit\newblock
  \usebibmacro{byeditor+others}%
  \newunit\newblock
  \printfield{version}%
  \newunit\newblock
  \printfield{journaltitle}%
  \newunit\newblock
  \iffieldundef{volume}
    {}
    {\printfield{volume}}
  \iffieldundef{number}
    {}
    {\printtext{(\printfield{number})}}
  \iffieldundef{pages}
    {}
    {\printtext{:\printfield{pages}},}
  \newunit\newblock
  \printfield{year}
  \newunit\newblock
  \iftoggle{bbx:eprint}
    {\usebibmacro{eprint}}
    {}%
  {\printtext{\printfield{url}}}
  \usebibmacro{finentry}%
}

\DeclareBibliographyDriver{misc}{%
  \usebibmacro{bibindex}%
  \usebibmacro{begentry}%
  \usebibmacro{author/editor+others/translator+others}%
  \setunit{\labelnamepunct}\newblock
  \usebibmacro{title}%
  \newunit\newblock
  \usebibmacro{byauthor}%
  \newunit\newblock
  \printfield{version}%
  \newunit\newblock
  \newunit\newblock
  \printfield{journaltitle}%
  \newunit\newblock
  \iffieldundef{volume}
    {}
    {\printfield{volume}}
  \iffieldundef{number}
    {}
    {\printtext{(\printfield{number})}}
  \newunit\newblock
  \iffieldundef{pages}
    {}
    {\printtext{:\printfield{pages},}}
  \newunit\newblock
  \newunit\newblock
  \iftoggle{bbx:eprint}
    {\usebibmacro{eprint}}
    {}%
  \newunit\newblock
  \usebibmacro{url+urldate}%
  \newunit\newblock%
  \usebibmacro{addendum+pubstate}%
  \setunit{\bibpagerefpunct}\newblock
  \usebibmacro{pageref}%
  \newunit\newblock
  \iftoggle{bbx:related}
    {\usebibmacro{related:init}%
     \usebibmacro{related}}
    {}%
  \usebibmacro{finentry}%
}

\DeclareFieldFormat{shorthandwidth}{#1}
\DeclareRangeChars{-}
\DeclareRangeCommands{\bibrangedash}

\DeclareCiteCommand{\cite}[\mkbibbrackets]
  {\usebibmacro{cite:init}%
   \usebibmacro{prenote}}
  {\usebibmacro{citeindex}%
   \usebibmacro{cite:comp}}
  {}
  {\usebibmacro{cite:dump}%
   \usebibmacro{postnote}}

\usepackage{booktabs,tabularx}
\newcolumntype{L}{>{\raggedright\arraybackslash}X}
\begin{document}

\title{The Promise and Challenges of Quantum Computing Potential Energy Surfaces}

\authorOne{Bryan Clark \\ Lucas K. Wagner}
\affiliationOne{Department of Physics, University of Illinois, Urbana-Champaign, IL, USA}

\authorTwo{Brenda M. Rubenstein}
\affiliationTwo{Department of Chemistry, Data Science Institute, Brown University, Providence, RI, USA}

\submitdate{October 29, 2026}
\publishdate{December 01, 2026}

\doiindex{10.25950/5e99f6d5}
\doilink{10.25950/5e99f6d5}

\maketitle

\begin{abstract}
Machine learned interatomic potentials (MLIPs) are now accurate enough that their errors are often smaller than those of the density functional theory data used to train them.
Further progress requires more accurate reference data, and quantum computers have been proposed as a source.
We frame this proposal as an error budget: quantum data offer advantage for generating potentials only if their total error, including basis set, statistical, and hardware errors, is smaller than that of the best classical method affordable for the same system, and only if enough data can be produced.
We review the main quantum algorithms and recent demonstrations of potentials trained on quantum data in this light.
The machine learning side of the workflow is ready: sparse, noisy data combined with transfer learning yield usable potentials.
The electronic structure side - quantum data produced by quantum hardware - is not yet competitive, since current  hardware demonstrations treat systems that classical methods already solve virtually exactly, in basis sets too small to be useful at this time. Nevertheless, we write this commentary so that researchers can evaluate the use of quantum data for MLIPs as quantum hardware continues to improve, hopefully to the point of advantage. 
\end{abstract}
\medskip

\section{Introduction}

Quantum computers are special-purpose computing devices that utilize quantum mechanical phenomena, most notably superposition, interference, and entanglement, to perform certain calculations exponentially faster than is possible on classical computers \cite{nielsen2010quantum}.
Until recently a largely theoretical construction, several fully-operational platforms now support approximately 1000 physical qubits with significantly larger machines on the horizon \cite{preskill2018quantum,castelvecchi2023ibm, mandelbaum2025ibm}.
With the advent of physical devices, the question of where quantum advantage can be achieved over classical devices becomes pertinent.
A natural candidate for this advantage is in the simulation of quantum mechanical systems; in fact, Richard Feynman's original proposal for quantum computers was motivated by the difficulty of simulating quantum systems on classical machines \cite{feynman2018simulating}.

This perspective focuses on using quantum computers to evaluate potential energy surfaces (PES) for molecular and materials simulation.
We frame the discussion around computing the electronic energies, $E(\vec{R})$, of systems across a manifold of nuclear configurations $\{\vec{R}\}$ as training data for a machine learning interatomic potential (MLIP) \cite{deringer2019machine}.
Rather than survey the field, we organize the article around a single question: \textit{when does quantum-computed data actually make an MLIP more accurate?}
Answering it requires comparing quantum computations not to density functional theory, but to the best classical many-body methods available for the same system.

\section{The Error Budget for Potential Energy Surfaces}

Potential energy surfaces map the energy of a molecular or material system as a function of its nuclear geometry, $E(\vec{R})$ \cite{cramer2013essentials}.
In most settings, the energy desired is the ground state energy of the system, $E_{0}$.
To determine this energy as a function of the nuclear coordinates, we must solve the many-electron Schr\"odinger equation:
\begin{equation}
    \hat{H} \Psi(\vec{X};\vec{R}) = E_0(\vec{R}) \Psi(\vec{X};\vec{R}),
\end{equation}
where $\vec{X}$ is the $3N_e$-vector of electronic coordinates and $\vec{R}$ is the $3N_{nuc}$ vector of nuclear coordinates, which are held fixed in the Born-Oppenheimer approximation.
Most \textit{ab initio} molecular dynamics \cite{marx2000ab} and optimization algorithms need $E_{0}(\vec{R})$ and its corresponding forces, which are the gradients of $E_{0}(\vec{R})$ with respect to $\vec{R}$.
MLIPs accelerate \textit{ab initio} molecular dynamics by training on these same data and rapidly predicting the energies of molecular geometries outside of the training set \cite{deringer2019machine, behler2007generalized,batatia2022mace}.

Most modern first-principles molecular simulations are based on Density Functional Theory (DFT) approximations to $E_0(\vec{R})$ \cite{koch2015chemist,jones2015density}.
These functionals are often unreasonably accurate for how simple they are; however, they can struggle to correctly describe strongly correlated systems, van der Waals interactions, and hydrogen bonding, among other challenging phenomena \cite{cohen2012challenges,medvedev2017density,mardirossian2017thirty}.
Historically, DFT has been treated as the ``ground truth'' for fitting MLIPs, because MLIP errors relative to DFT were larger than the DFT errors themselves.
Over the past few years, with improvements in models and training driven by this community, the errors in the best MLIPs have become smaller than the errors in DFT.

\begin{figure}[h]
\centering
\begin{tikzpicture}[
  node distance=3.5cm,
  every node/.style={font=\sffamily},
  point/.style={circle, draw, fill=black!10, minimum size=1.2cm, inner sep=2pt}
]
  \node[point] (exact) at (90:3)  {exact};
  \node[point] (dft)   at (210:3) {DFT};
  \node[point] (mlip)  at (250:3) {MLIP};
  \draw[thick] (exact) -- node[midway, left,  xshift=-4pt] {$\epsilon_{\mathrm{DFT}}$}      (dft);
  \draw[thick] (exact) -- node[midway, right, xshift= 4pt] {$\epsilon_{\mathrm{tot}}$}     (mlip);
  \draw[thick] (dft)   -- node[midway, below, xshift=-6pt] {$\epsilon_{\mathrm{MLIP}}$} (mlip);
\end{tikzpicture}
\caption{Error triangle relating exact, DFT, and MLIP evaluations of the forces and energy. Each edge is labeled by the error $\epsilon$ between the two connected methods.}
\label{fig:error-triangle}
\end{figure}
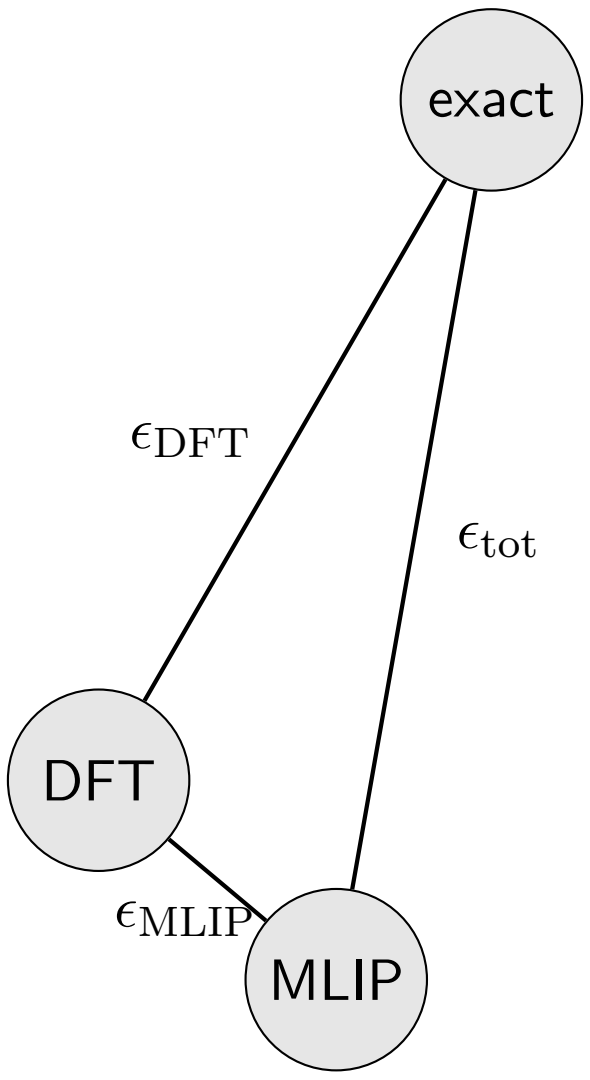

To make this precise, suppose we are interested in a property $P$, such as a diffusion constant, free energy, or pressure-volume curve \cite{allen1987computer}.
We fit an MLIP to approximate solutions of the Schr\"odinger equation and use it in molecular dynamics to predict $P$.
Following the analysis in Ceperley \cite{Ceperley_2024}, the errors in the forces and energies from the two parts of this workflow add as
\begin{equation}
    \epsilon_{tot}^2 =  \epsilon_{MLIP}^2 + \epsilon_{ai}^2,
\end{equation}
where $\epsilon_{MLIP}$ is the MLIP error relative to its training data and $\epsilon_{ai}$ is the error of the \textit{ab initio} method that produced the data.
This is depicted in Fig.~\ref{fig:error-triangle} for the case $\epsilon_{ai}=\epsilon_{DFT}$.

We are now often in the situation where $\epsilon_{MLIP} \ll \epsilon_{DFT}$.
If the predicted property is then not accurate enough, the only remedy is a better estimate of $E_0(\vec{R})$.
Classical higher-accuracy methods such as coupled cluster theory \cite{chen2023data} and quantum Monte Carlo \cite{slootman2024accurate,huang2022machine,kurian2026nuclear} are already used for this purpose, often by correcting a model trained on abundant DFT data using transfer \cite{chen2023data}, $\Delta$- \cite{ramakrishnan2015big}, or meta-learning \cite{allen2024learning}.

Quantum computers are a candidate source of such data.
The error budget makes clear what they must achieve.
Quantum-computed data lower $\epsilon_{tot}$ only if:
\begin{enumerate}
  \item $\epsilon_{MLIP}$ is small enough that a better $\epsilon_{ai}$ is visible at all;
  \item $\epsilon_{QC} < \epsilon_{cl}$, where $\epsilon_{QC}$, the total error in energies produced by a quantum computer, includes basis set, ansatz or subspace, statistical, and hardware errors, and $\epsilon_{cl}$ is the error of the best classical method affordable for the same system; and
  \item Enough configurations, and ideally forces, can be computed at that accuracy needed to train the model.
\end{enumerate}
The rest of this perspective examines quantum algorithms and recent demonstrations against conditions 2 and 3.

\section{Quantum Computation in Brief}

Quantum computers are constructed from qubits, two-level quantum systems that can be placed in a superposition.
A run of a quantum computer executes a quantum circuit consisting of a series of gates, each acting on one or two qubits, and ending in a stochastic measurement of the state of all of the qubits \cite{nielsen2010quantum}.
Because measurement collapses the state to a single classical bit-string, estimating an expectation value to absolute error $\delta$ requires a number of repetitions, or shots, that scales as $1/\delta^2$.
The cost of a computation is then roughly the product of the circuit depth, the number of distinct circuits, and the number of shots per circuit.

Current devices, built from superconducting circuits \cite{kjaergaard2020superconducting,google2025quantum}, trapped ions \cite{pino2021demonstration}, neutral atoms \cite{bluvstein2024logical}, or photons \cite{wang2020integrated} are noisy intermediate-scale quantum (NISQ) devices with hundreds to thousands of physical qubits and no error correction \cite{preskill2018quantum}.
State-of-the-art two-qubit gate errors are about $0.1\%$, so quantum information is effectively lost after on the order of 1000 two-qubit gates.
Quantum error correction removes this limit by encoding each logical qubit in many physical qubits \cite{terhal2015quantum, campbell2017roads, google2025quantum} at the price of a 100 to 1000-fold overhead in qubits, substantial classical decoding, and a much slower logical clock \cite{google2025quantum}. 
The circuit depth therefore determines both the wall-clock cost of an algorithm and whether it can run at all before error correction is available.

\section{Quantum Algorithms for the Ground State Energy}

We focus on computing the ground state energy $E_0(\vec{R})$ at fixed nuclear coordinates, so that the quantum computer takes the place of a classical electronic structure calculation \cite{bauer2020quantum,mcardle2020quantum,motta2022emerging}.
There is no generic efficient procedure for obtaining the ground state energy of an arbitrary Hamiltonian, even on a quantum computer; algorithms may nonetheless be efficient in practice for the physical Hamiltonians of interest \cite{lee2023evaluating}.
As typically applied, all of the algorithms below work in a second-quantized basis of $n_q/2$ spatial orbitals, one qubit per spin orbital, and so inherit the basis set errors of classical quantum chemistry.
Table~\ref{tab:alg} summarizes their properties as sources of training data.

\begin{table}[t]
\small
\caption{Quantum algorithms for $E_0(\vec R)$, viewed as sources of MLIP training data.}
\label{tab:alg}
\begin{tabularx}{\linewidth}{@{}l L L L L L@{}}
\toprule
 & Output & Main cost & Error character & Forces & Largest hardware run \\
\midrule
VQE & Variational energy within the ansatz & Iterations $\times$ parameters $\times$ terms $\times$ $\epsilon^{-2}$ $\times$ depth & Ansatz error; shot noise; hardware bias; barren plateaus & Finite Difference or Hellmann-Feynman \cite{o2019calculating,lai2023accurate} & Tens of qubits \cite{zhao2023orbital,Arute_Science,weaving2025contextual}  \\
QPE & Eigenvalue, with probability $|\langle\phi|\Psi_0\rangle|^2$ & Depth $\sim \epsilon^{-1}\times$ cost of applying $\hat H$ & Exact in the basis up to $\epsilon$; needs error correction; initial-state overlap & Proposed \cite{o2022efficient} & Few-qubit proofs of principle \cite{OMalley_PRX,Yamamoto_QECQPE} \\
SQD / QSCI & Variational energy from classical diagonalization in sampled determinants & Classical diagonalization in the sampled space & Upper bound; no shot noise in final energy; accuracy set by subspace quality & Hellmann--Feynman in the subspace & 77 qubits \cite{robledo2025chemistry} \\
QC-QMC & AFQMC energy with quantum trial state & Shots for overlaps per walker step & Statistical error; reduced phaseless bias & Not demonstrated & 16 qubits \cite{huggins2022unbiasing} \\
\bottomrule
\end{tabularx}
\end{table}

\paragraph{Variational quantum eigensolver.}
In VQE, a parameterized quantum circuit is used as a variational wave function whose parameters are varied until the lowest-energy state within the manifold of circuits is found \cite{tilly2022variational,cerezo2021variational,peruzzo2014variational}.
The quantum computer estimates the energy and its gradients, and a classical computer updates the parameters.
Unlike classical automatic differentiation, the cost of computing all gradients scales linearly with the number of parameters, and each is a noisy estimate with error decreasing as $1/\sqrt{M}$ in the number of measurements $M$.
VQE is only as accurate as its ansatz, and more expressive circuits are deeper and more costly to evaluate; example ansatz include unitary coupled cluster \cite{peruzzo2014variational}, ADAPT \cite{grimsley2019adaptive}, and unitary cluster Jastrow \cite{matsuzawa2020jastrow} .
VQE has been applied to small molecules including H$_2$ \cite{o2016scalable}, LiH \cite{kandala2017hardware}, and hydrogen chains \cite{google2020hartree}, as well as simplified models of Fe-S clusters \cite{tazhigulov2022simulating}, with system size limited by hardware noise.

\paragraph{Quantum phase estimation and the quantum singular value transformation.}
QPE \cite{aspuru2005simulated,abrams1999quantum} projects an initial state onto an eigenstate and returns its energy, succeeding with a probability proportional to either the squared overlap or overlap of the initial state with the ground state.
Preparing a state with sufficient overlap is often a major obstacle.
In exchange, the energy is exact within the basis up to a precision $\epsilon$ at a cost scaling as $\epsilon^{-1}$ rather than $\epsilon^{-2}$.
The required circuit depths are far beyond that currently offered by NISQ hardware, so QPE for molecules awaits error correction. Quantum singular value transformation (QSVT) algorithms, in which Hamiltonians are block-encoded into unitaries, have also been proposed to model molecules, but possess circuit depths too deep for modern hardware \cite{gilyen2019quantum,martyn_PRXquantum}. 

\paragraph{Sample-based quantum diagonalization.}
SQD and the closely related quantum-selected configuration interaction use the quantum computer only to generate bit-strings, which are interpreted as determinants \cite{robledo2025chemistry}.
The Hamiltonian is then projected into the space spanned by the sampled determinants and diagonalized classically.
The resulting energy is variational and free of shot noise, which makes SQD far more robust to hardware errors than VQE, and has allowed calculations on up to 77 qubits \cite{robledo2025chemistry}.
Forces follow from the Hellmann--Feynman theorem within the subspace.
The accuracy, however, is set entirely by the quality of the sampled subspace, and recent assessments have questioned whether hardware samples improve on classically selected determinants \cite{raisuddin2025promisepracticebenchmarkingquantum,gaberle2026criticalassessmentsamplebasedquantum}.

\section{Training MLIPs with Quantum Energies}

Many MLIPs can be trained on quantum-computed energies, including Behler-Parrinello neural networks \cite{behler2007generalized}, Gaussian Approximation Potentials \cite{bartok2010gaussian}, DeepMD \cite{zhang2018deep}, and equivariant message-passing networks such as MACE \cite{batatia2022mace} and Allegro \cite{allegromusaelian2023learning}.
The usual considerations of training efficiency, accuracy, and generalizability apply, but three features of quantum data differ from conventional training on classical data.

First, quantum data carry statistical error bars, unlike deterministic DFT data.
There is a tradeoff between converging the error bars on individual energies and sampling more configurations.
As demonstrated in Ref.~\cite{Ceperley_2024} for quantum Monte Carlo data, more data, even if noisy, often beat fewer, higher-quality data when fitting full potential energy surfaces.
This holds if the noise is unbiased; 
hardware noise is not, and can shift energies systematically between configurations.

Second, quantum data are scarce, so a full potential energy surface cannot be trained on quantum data except for the smallest systems.
Most work therefore uses $\Delta$- \cite{ramakrishnan2015big,smith2017ani}, transfer \cite{chen2023data,Pan_Yang_Transfer}, or meta-learning \cite{allen2024learning}, in which a model trained on abundant classical data is corrected with a small number of quantum energies.
Foundation models trained on many systems open the possibility of fine-tuning directly on quantum data without an intermediate system-specific classical model \cite{wood2026family,allen2024learning}.

Third, forces are difficult to obtain on quantum hardware.
Proposals exist \cite{o2022efficient, o2019calculating}, but few practical implementations have been demonstrated, even though MLIP training benefits significantly from forces.
One workaround is a multi-headed model that predicts energies and forces from a fused data set of classical energies and forces and quantum energies \cite{rubensteinmetaphosphate}.

\section{Demonstrations}

Table~\ref{tab:demo} lists potential energy surfaces built from quantum data.
Tao \textit{et al.} trained neural networks to predict the parameters of unitary coupled cluster ansatzes along low-dimensional scans of small molecules, reducing the cost of each VQE energy by a factor of hundreds \cite{tao2022exploring}.
Khan \textit{et al.}, including authors of this perspective, trained Behler-Parrinello and MACE models for the water monomer in the STO-6G basis using ADAPT-VQE energies from IBM hardware \cite{khan2024quantum}.
Raw VQE errors were an order of magnitude larger than chemical accuracy, so the energies were post-processed with SQD; with fewer than 200 such points and transfer learning from DFT, the resulting potential reproduced the vibrational dynamics of the exact solution in that basis.
The same approach was applied to the reactive hydrolysis of metaphosphate, PO$_3^-$ + H$_2$O, using 44 qubits after downfolding from 192 \cite{larose2026cost,rubensteinmetaphosphate}.
Finally, the FreeQuantum pipeline proposes QPE energies for the quantum region of QM/MM binding free energy calculations, but leaves a hardware demonstration to the future \cite{gunther2026use}.

\begin{table}[t]
\small
\caption{Potential energy surfaces built from quantum data. The last column gives the classical cost of solving the same Hamiltonian.}
\label{tab:demo}
\begin{tabularx}{\linewidth}{@{}l L l l L L L@{}}
\toprule
Ref. & System & Basis & Qubits & Method & Data & Classical cost, same Hamiltonian \\
\midrule
\cite{tao2022exploring} & H chains, LiH, BeH$_2$, HeH$^+$ & STO-3G & $\le 10$ & UCC-VQE, NN predicts parameters; simulator & 1D--2D scans & FCI, trivial \\
\cite{khan2024quantum} & H$_2$O & STO-6G & 14 & ADAPT-VQE + SQD, IBM & $<200$ energies; transfer from DFT & FCI: 441 determinants, milliseconds \\
\cite{rubensteinmetaphosphate,larose2026cost} & PO$_3^-$ + H$_2$O & downfolded & 192 / 44 & VQE + SQD, multi-head model & dozens of configurations selected from classical MD trajectories and Nudged Elastic Band calculations & 22-orbital active space: Coupled Cluster feasible \\ \\
\cite{gunther2026use} & QM/MM binding & n/a & n/a & QPE (proposed) & Transfer from DFT & No hardware data yet \\
\bottomrule
\end{tabularx}
\end{table}

These studies establish that the machine learning side of the workflow is ready.
Sparse, noisy energies combined with classical data through transfer learning give usable potentials, and multi-headed models can work around the lack of quantum forces.
What they do not yet establish is condition 2 of Sec.~2: in every case so far, the same Hamiltonian can be solved as accurately or more accurately on a classical computer.

\section{Where Things Stand}

\begin{figure}[t]
\centering
\includegraphics[width=\linewidth]{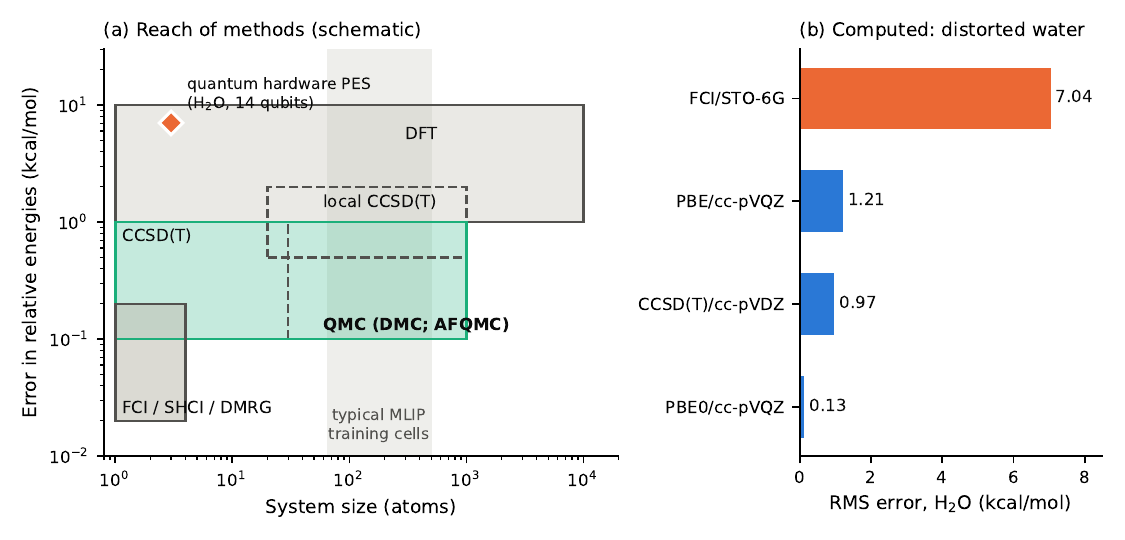}
\caption{(a) Approximate accuracy and system-size reach of electronic structure methods used to generate MLIP training data. Boxes are rough estimates. The diamond marks the quantum hardware water potential of Ref.~\cite{khan2024quantum}, placed at the error of the exact answer in its 14-qubit basis. (b) RMSE in relative energies for 20 distorted water geometries, relative to CCSD(T)/cc-pVQZ. FCI/STO-6G is the best result any quantum computation in that basis can give.}
\label{fig:accuracy}
\end{figure}

If the goal is reference data more accurate than DFT, the relevant comparison is between quantum hardware and classical many-body methods, not between quantum hardware and DFT.
Figure~\ref{fig:accuracy}(a) sketches this comparison.
Coupled cluster and quantum Monte Carlo methods already reach sub-kcal/mol accuracy for systems of hundreds of atoms, the size of typical MLIP training cells, and both have been used to train MLIPs \cite{chen2023data,slootman2024accurate,huang2022machine}.
Quantum hardware demonstrations sit at a few atoms.

The basis set matters more than the solver.
In Figure~\ref{fig:accuracy}(b), we show this for 20 distorted water geometries with different methods and basis sets. 
The quality of the basis sets goes as STO-6G (worst), cc-pVDZ, cc-pVTZ, and finally cc-pVQZ (best).
Even an exact solution in the 14-qubit STO-6G basis has an RMSE of 7~kcal/mol in the relative energies of distorted water, compared with 1.2~kcal/mol for PBE and 0.13~kcal/mol for PBE0 in essentially converged basis sets of cc-pVQZ (Fig.~\ref{fig:accuracy}(b)).
A perfect quantum computer in that basis would produce worse training data than DFT.
A single water molecule in the cc-pVTZ basis requires 116 qubits, and a 64-molecule training cell in the same basis requires over 7000.

The open question is therefore entirely on the electronic structure side: whether there is a class of systems, presumably strongly correlated ones in moderately-sized active spaces, for which $\epsilon_{QC} < \epsilon_{cl}$ at a cost that permits hundreds of configurations.

\section{Outlook}

Hardware roadmaps suggest that machines with thousands of physical qubits will be available by 2030 \cite{mandelbaum2025ibm}, and fragmentation and embedding methods can break larger problems into pieces that fit on such devices.
Assuming these machines come online, qubit count will therefore not be the main limitation.
Circuits that produce meaningful energies require depths of at least tens of thousands of gates and millions to billions of measurements, gate errors compound over such circuits, and each shot takes microseconds, so statistically converged energies take hours to days.
Error correction is required regardless of qubit count, and multiplies the cost further.
Whether enough data can be generated (i.e., criterion 3 from Section 2) depends on how large that cost will be.

For the foreseeable future, DFT will remain the source of abundant moderate-accuracy data, and coupled cluster, quantum Monte Carlo, selected configuration interaction, and tensor network methods will remain the source of high-accuracy reference data.
Quantum hardware calculations to date, including those post-processed with SQD, have not yet surpassed the accuracy of these methods for any published system.
We look forward to the day when error correction and further hardware advances change this state of affairs and quantum computation can competitively yield accurate energies and forces for training.


\printbibliography

\end{document}